\documentclass[aps,prl,twocolumn,superscriptaddress,amsmath,amssymb,floatfix]{revtex4-2}
\usepackage{graphicx}
\usepackage[dvipsnames]{xcolor}
\usepackage[colorlinks=true,linkcolor=MidnightBlue,citecolor=MidnightBlue,urlcolor=MidnightBlue]{hyperref}

\newcommand{\avg}[1]{\langle #1\rangle}
\newcommand{\sigmin}{\sigma_{\min}}
\newcommand{\sigmax}{\sigma_{\max}}
\begin{document}

\title{Binary size-ratio windows guide crystal selection in size-disperse hard spheres}

\author{Appala Naidu Rayavarapu}
\affiliation{Department of Chemical Engineering, National Institute of Technology Warangal, 506004 Telangana, India}
\author{Michael Engel}
\email{michael.engel@fau.de}
\affiliation{Institute for Multiscale Simulation, Friedrich-Alexander-Universit\"at Erlangen-N\"urnberg, 91058 Erlangen, Germany}
\author{Praveen K. Bommineni}
\email{praveen@nitw.ac.in}
\affiliation{Department of Chemical Engineering, National Institute of Technology Warangal, 506004 Telangana, India}

\date{\today}

\begin{abstract}
Hard spheres with a continuous size distribution can form crystals known from binary mixtures, but what selects the crystal is unclear.
We simulate three contrasting size distributions with fixed and adaptive particle sizes.
In both cases, close-packed and Laves crystals form in nearly the same regions of the state diagram for all three distributions.
These regions largely follow the binary crystallization windows when expressed in terms of an effective size ratio: the mean diameter of the smallest two thirds of the spheres divided by that of the largest third.
This ratio closely matches the site-size ratio in Laves crystals because the spheres sort by size onto the two types of crystal site.
Distribution shape nevertheless strongly affects the Laves fraction and crystallization time.
With adaptive sizes, AlB$_2$ can also form at a local site-size ratio in or near its binary window, even when the effective size ratio of the overall distribution lies outside it.
\end{abstract}

\maketitle

\textit{Introduction.}---Particles of different sizes form many crystal structures, from intermetallic compounds to colloidal crystals and nanoparticle superlattices~\cite{FrankKasper1958,Bartlett1992,Eldridge1993,Shevchenko2006}.
Hard spheres, which interact only through excluded volume, provide a simple model for understanding this diversity.
In binary hard-sphere mixtures, crystal stability and spontaneous crystallization depend on the size ratio $\alpha=\sigma_\mathrm{S}/\sigma_\mathrm{L}$ of small and large spheres and on composition~\cite{Hopkins2011,Hynninen2007,FilionDijkstra2009,LaCour2022,Dasgupta2020,Wang2021}.
In previous simulations, we found distinct size-ratio windows for the spontaneous crystallization of face-centered cubic (fcc), Laves, AlB$_2$, and NaZn$_{13}$ structures~\cite{Bommineni2020}.

Real colloids, however, have a spread of sizes~\cite{PuseyVanMegen1986,Royall2024}, measured by the dispersity $D$, the standard deviation of the diameter divided by its mean.
Dispersity slows crystal nucleation~\cite{AuerFrenkel2001,Schope2006} and limits crystallization into a single fcc phase, yet at higher dispersity hard spheres can form the more complex crystals of binary mixtures.
We previously found Laves and NaZn$_{13}$ phases for Gaussian size distributions~\cite{Bommineni2019}.
Other studies found AlB$_2$ in simulations~\cite{Coslovich2018} and Laves phases in experiments on silica colloids~\cite{Cabane2016,Bareigts2020}.

Microgels~\cite{Pelton2000,Karg2019,Scotti2016}, block copolymer micelles~\cite{BolhuisFrenkel1997,Lodge2022}, and nanoparticles with soft shells~\cite{Almomani2025} can adjust their sizes to fit crystal sites.
Different particle sizes can thus emerge during self-assembly, as in Frank--Kasper phases of micellar and polymeric materials~\cite{Lee2010,Lee2014,BaezCotto2018,Reddy2018} and nanoparticle superlattices~\cite{Travesset2017,Hajiw2015}.
We distinguish systems with fixed and adaptive particle sizes, referred to as static and dynamic dispersity in our earlier work~\cite{Bommineni2019}.
For adaptive sizes, a reference distribution describes intrinsic size preferences rather than a fixed size population~\cite{LinRotenbergDzubiella2020,BaulDzubiella2021}.

A continuous size distribution has neither a single size ratio nor a prescribed binary composition.
Two distributions with the same dispersity can contain very different numbers of small and large particles.
The shape of the distribution affects random close packing~\cite{DesmondWeeks2014,Vaibhav2026,Anzivino2023}, and might likewise affect which crystal forms.
Lindquist \textit{et al.} found Laves phases with similar site-size ratios for four distribution shapes at a single dispersity~\cite{Lindquist2018}.
This raises the reverse question: can binary crystallization windows tell us which crystal forms from a continuous distribution of a given shape, rather than only which sizes a given crystal selects?
We investigate this question for three distribution shapes, with fixed and adaptive sizes.

\begin{figure*}
\includegraphics[width=\textwidth]{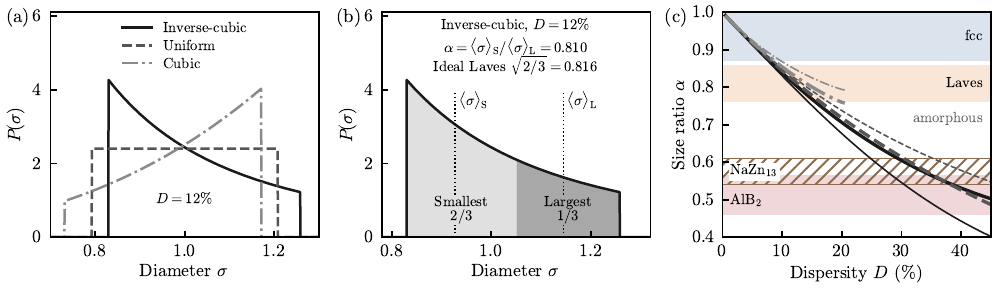}
\caption{\label{fig:design}Size distributions and their effective size ratios.
(a) Reference distributions $P(\sigma)$ at $D=12\%$.
(b) Inverse-cubic distribution at $D=12\%$, divided by number into the smallest $2/3$ and largest $1/3$ of spheres.
Dotted lines mark the mean diameters ($\alpha=0.810$, close to the ideal Laves ratio $\sqrt{2/3}=0.816$).
(c) Effective size ratio $\alpha$ versus dispersity $D$ for a large-sphere fraction of $1/3$ (thick lines) and $1/14$ (thin lines); line styles as in (a).
The cubic distribution exists only up to $D=20.4\%$.
Binary windows of spontaneous crystallization~\cite{Bommineni2020}: fcc ($\alpha\ge0.87$), Laves ($0.76$--$0.86$), AlB$_2$ ($0.46$--$0.565$), and NaZn$_{13}$ ($0.54$--$0.61$, hatched).
Unshaded: amorphous states ($0.57\le\alpha\le0.75$, one third large spheres).}
\end{figure*}

\textit{Model and methods.}---We simulate hard spheres with three bounded reference size distributions $P(\sigma)$ of mean diameter $\avg{\sigma}=1$ [Fig.~\ref{fig:design}(a)].
The inverse-cubic distribution ($P(\sigma)\propto\sigma^{-3}$) is rich in small spheres (positive skewness), the cubic distribution ($P(\sigma)\propto\sigma^3$) is rich in large spheres (negative skewness), and the uniform distribution is symmetric.
For the inverse-cubic distribution, equal diameter intervals contain equal amounts of particle volume on average.
The diameter bounds are fixed by $D$.
The upper bound prevents a single sphere from acquiring a macroscopic fraction of the particle volume~\cite{Zhang1999,Blaak2000,BlaakCuesta2001}.

We combine event-driven molecular dynamics~\cite{AlderWainwright1960,Bannerman2014} with Monte Carlo moves~\cite{Bommineni2019}.
With fixed sizes, colliding spheres attempt to exchange their diameters (swap moves), leaving the overall size distribution unchanged~\cite{GrigeraParisi2001,Berthier2016,Ninarello2017}.
With adaptive sizes, a sphere and a neighbor attempt to exchange volume at constant packing fraction (resize moves), with an intrinsic free energy $-k_\mathrm{B}T\ln P(\sigma)$ per sphere~\cite{Bommineni2019,BommineniEngelJCP}.
In dilute-system tests the resize move reproduces $P(\sigma)$ within statistical error.

We start from random fluid configurations with $N=1000$ spheres on a grid of packing fraction $0.53\le\phi\le0.63$ and reference dispersity $1\%\le D\le20\%$ (steps of $0.01$ and one percentage point), and analyze them at $t=4\times10^5\,\tau$, with microscopic time unit $\tau$.
We classify each sphere by comparing its Voronoi index with reference crystal and fluid environments~\cite{Bommineni2019,Engel2021injavis}, and label each state point by the crystal that forms in at least half the simulations.
We count both cubic C15 (MgCu$_2$) and hexagonal C14 (MgZn$_2$) as Laves phases.
Independent runs agree on the structure at about $95\%$ of state points, as do the $N=1000$ and $N=5000$ state diagrams for the inverse-cubic and uniform distributions with fixed sizes.
We also grow representative crystals with $N=5000$.
Details of the model, methods, and checks are given in the Supplemental Material~\cite{SMnote} (Secs.~S1 and S2).

\textit{Effective size ratio.}---To compare a continuous distribution with a binary mixture, we split the distribution by number according to the stoichiometry of the candidate crystal.
For Laves phases and AlB$_2$, we take the smallest two thirds and the largest third of the spheres [Fig.~\ref{fig:design}(b)]; for NaZn$_{13}$, the split is $13/14$ to $1/14$ instead.
The effective size ratio $\alpha=\avg{\sigma}_\mathrm{S}/\avg{\sigma}_\mathrm{L}$ is the ratio of the two mean diameters.
It is the smallest such ratio among all partitions of the entire distribution at this composition (Sec.~S1.2).
A crystal that incorporates only a subset of the spheres may achieve a smaller ratio.

At equal dispersity, the effective size ratios of the three reference distributions for the $1/3$ split differ by at most $0.02$ up to $D=12\%$ and by up to $0.05$ at $D=20\%$ [Fig.~\ref{fig:design}(c)].
As $D$ increases, $\alpha$ decreases, entering the binary Laves window at $D\approx8.5\%$--$9.5\%$ and leaving it at $D\approx16\%$--$20\%$, depending on the shape.
The binary windows thus suggest similar dispersity ranges for Laves crystallization.
For the simulated configurations, we compute $\alpha$ from the final diameters, which accounts for size adaptation.

\begin{figure*}
\includegraphics[width=\textwidth]{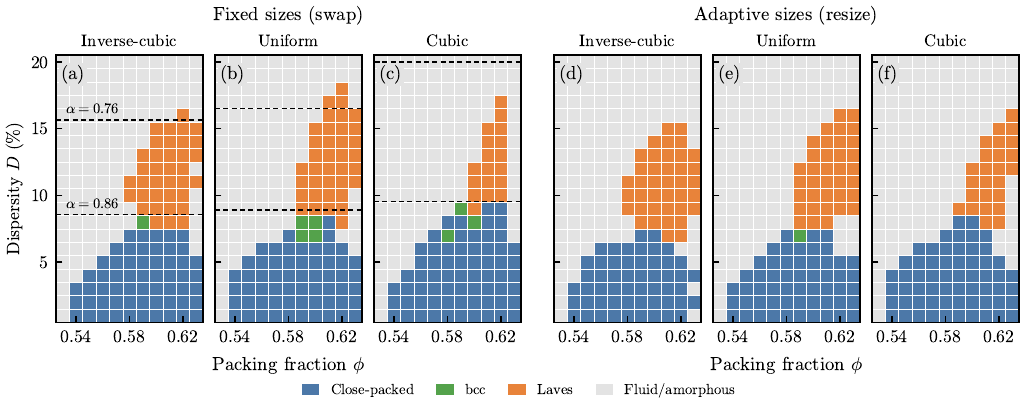}
\caption{\label{fig:states}State diagrams in packing fraction $\phi$ and reference dispersity $D$ at $t=4\times10^5\,\tau$ ($N=1000$) for (a)--(c) fixed sizes and (d)--(f) adaptive sizes.
Close-packed includes fcc and hexagonal close-packed (hcp) structures; fluid and amorphous states are grouped together.
Dashed lines in (a)--(c) mark the dispersities corresponding to the binary Laves boundaries ($\alpha=0.86$ and $0.76$); for adaptive sizes, $\alpha$ depends on the final distribution.}
\end{figure*}

\begin{figure*}
\includegraphics[width=\textwidth]{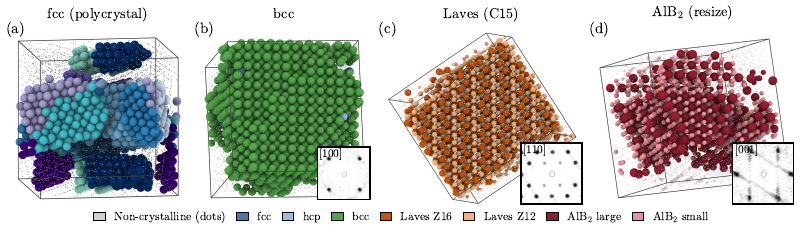}
\caption{\label{fig:snap}Crystals of the inverse-cubic distribution ($N=5000$).
(a) fcc polycrystal, $\phi=0.63$, $D=4\%$; the ten grains are shown in different colors, independent of the legend.
(b) bcc, $\phi=0.59$, $D=8\%$.
(c) Laves (C15), $\phi=0.61$, $D=12\%$; slab with Z16 (16 neighbors, dark) and Z12 (12 neighbors, light) sites.
(d) AlB$_2$ coexisting with fluid, adaptive sizes, $\phi=0.63$, $D=21\%$; large spheres in simple-hexagonal environments (dark) and small spheres in trigonal prisms (light).
Crystalline spheres in (a) and (b) are identified by polyhedral template matching~\cite{Larsen2016}.
The entire periodic box is shown; gray dots represent non-crystalline spheres and, in (c), spheres outside the slab.
Insets: diffraction patterns along [100] (b), [110] (c), and [001] (d).}
\end{figure*}

\textit{State diagrams.}---The three distributions give remarkably similar state diagrams, with both fixed and adaptive sizes (Fig.~\ref{fig:states}).
At high packing fractions, close-packed crystals form at low $D$ and Laves phases at intermediate $D$; at high $D$ within this grid the systems remain fluid or amorphous.
Close-packed crystallization ends at $D=7\%$--$9\%$, consistent with estimates of the terminal dispersity of a single fcc phase~\cite{Pusey1987,BolhuisKofke1996,KofkeBolhuis1999}.
Between the close-packed and Laves regions, body-centered cubic (bcc) crystals form at a few state points, mostly with fixed sizes.
In the larger system a bcc grain grows to contain about $60\%$ of the spheres [Fig.~\ref{fig:snap}(b)].
The Laves region begins at $\phi=0.58$--$0.60$, and its edges in $D$ agree within two percentage points across the three distributions at most packing fractions (Sec.~S4.1).

The state diagrams largely follow the binary windows.
With fixed sizes, close-packed crystallization ends near $\alpha=0.86$, and the Laves region lies mostly between the two dashed lines in Fig.~\ref{fig:states}(a)--(c), extending at most two grid steps in $D$ beyond them.
A few runs of the cubic distribution with fixed sizes contain Laves order at $\alpha$ slightly above $0.86$ (Sec.~S2.3).
With adaptive sizes, the correspondence is established retrospectively by plotting the state diagrams against $\alpha$ of the final configurations (Fig.~S1).
Within our grid resolution, $\alpha$ does not align the Laves boundaries better than $D$ (Sec.~S4.2), but relates them to independently established binary windows.
At equal $\alpha$, Laves crystallization begins at a packing fraction about $0.02$--$0.03$ higher than in binary hard spheres (Fig.~S2), although the simulation protocols differ.

\begin{figure}
\includegraphics[width=\columnwidth]{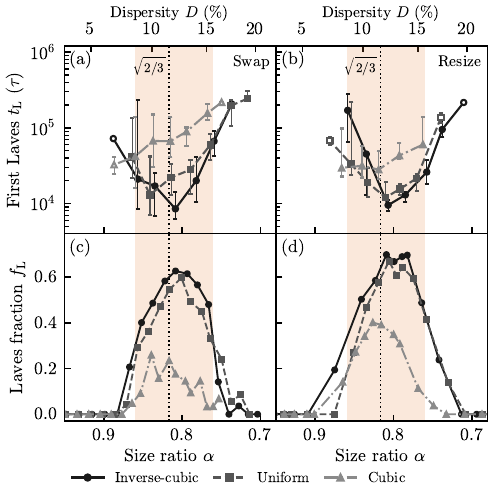}
\caption{\label{fig:amount}Laves crystallization for fixed (a, c) and adaptive (b, d) sizes ($N=1000$, $0.60\le\phi\le0.62$).
(a, b) Time to first Laves $t_\mathrm{L}$: median over simulations that form Laves, in bins of $\Delta\alpha=0.025$, with interquartile ranges; open symbols indicate fewer than three simulations.
(c, d) Laves fraction $f_\mathrm{L}$ at $4\times10^5\,\tau$, averaged over all runs at one $D$.
The effective size ratio $\alpha$ of the final configurations decreases to the right; top axis: corresponding dispersity of the inverse-cubic reference distribution.
Orange band: binary Laves window; dotted line: ideal Laves ratio $\sqrt{2/3}$.}
\end{figure}

\textit{Laves crystallization.}---Within the Laves window, both the size ratio and the distribution shape affect how fast and how much crystal forms (Fig.~\ref{fig:amount}).
We measure the Laves fraction $f_\mathrm{L}$, the fraction of spheres in Laves environments, and the time to first Laves $t_\mathrm{L}$, the time of the first saved configuration with $f_\mathrm{L}\ge0.05$.
These times characterize the hybrid simulation dynamics and should not be interpreted as physical nucleation times.
For all three distributions, with fixed or adaptive sizes, the mean Laves fraction peaks at $\alpha=0.80$--$0.84$, near the ideal Laves ratio $\sqrt{2/3}$.
For the inverse-cubic and uniform distributions, $t_\mathrm{L}$ is shortest, about $10^4\,\tau$, at $\alpha=0.80$--$0.85$ and increases toward the edges of the window (Sec.~S5.1).

The peak mean Laves fraction is $0.60$--$0.70$ for the inverse-cubic and uniform distributions, but only $0.26$ (fixed sizes) and $0.40$ (adaptive sizes) for the cubic distribution.
This ranking does not change in the simulations extended to $10^6\,\tau$ (Fig.~S3).
The cubic distribution also forms Laves more slowly ($t_\mathrm{L}\ge2.8\times10^4\,\tau$).
Despite its similar effective size ratio, the cubic reference distribution contains the fewest spheres near the small Laves site size (Fig.~S4), consistent with slower crystallization and a lower yield.
The higher Laves fraction with adaptive sizes suggests that size changes partly compensate for this shortage.

\begin{figure*}
\includegraphics[width=\textwidth]{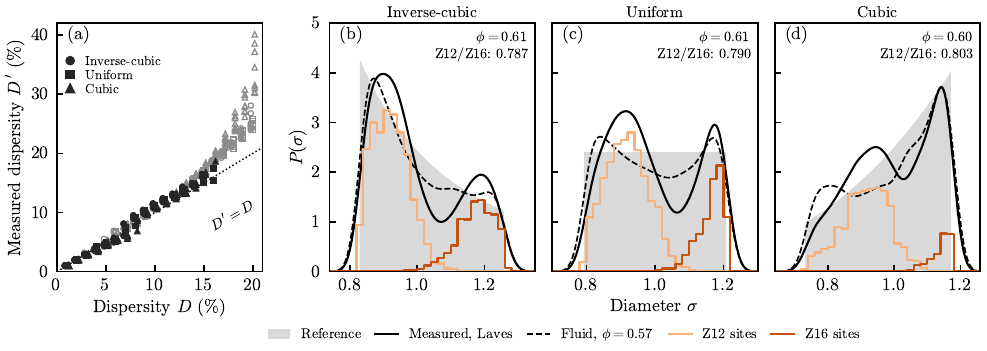}
\caption{\label{fig:sizes}Size distributions with adaptive sizes ($N=1000$, $t=4\times10^5\,\tau$).
(a) Measured dispersity $D'$ versus reference dispersity $D$ for $0.56\le\phi\le0.63$; filled symbols: crystals; open: fluid or amorphous; dotted line: $D'=D$.
(b)--(d) Size distributions at $D=12\%$ for Laves-forming states, compared with the reference distributions and fluids at $\phi=0.57$.
Size distributions on Z12 and Z16 sites are shown in light and dark orange, respectively; numbers give $\phi$ and the ratio of their mean diameters.}
\end{figure*}

\textit{Size sorting.}---To understand the agreement with the binary Laves window, we examine the diameters of spheres on the two types of Laves site.
Laves crystals have small-sphere sites with $12$ neighbors (Z12) and large-sphere sites with $16$ neighbors (Z16) [Fig.~\ref{fig:snap}(c)].
For Laves crystals ($N=1000$), $95\%$--$96\%$ of the spheres on Z16 sites belong to the largest third of all spheres, and $99\%$ of those on Z12 sites belong to the smallest two thirds, for both fixed and adaptive sizes.
The median absolute difference between the site-size ratio (the mean Z12 diameter divided by the mean Z16 diameter) and $\alpha$ of the same configuration is less than $0.01$; in the C15 crystal of Fig.~\ref{fig:snap}(c), both are $0.810$.
The stoichiometric partition thus reproduces the size contrast within the crystal even when not all spheres enter it.
Unlike the fractionation into several fcc phases predicted at higher dispersity~\cite{Bartlett1998,FasoloSollich2003,SollichWilding2010}, here a single crystal contains two size populations.
Our close-packed polycrystals show little size fractionation between grains, whose mean diameters differ by at most a few percent [Fig.~\ref{fig:snap}(a) and Sec.~S3].

Even with adaptive sizes, the measured dispersity $D'$ stays within $1.5$ percentage points of $D$ for the crystalline states in Fig.~\ref{fig:sizes}(a).
Inside Laves crystals, however, the spheres form two narrow size populations [Fig.~\ref{fig:sizes}(b)--(d)], with relative standard deviations of $6.6\%$ and $3.6\%$ on Z12 and Z16 sites, compared with $D'=12.7\%$ for all spheres.
The site-size ratios ($0.79$--$0.80$) lie within the binary window.
In the fluid at $\phi=0.57$, the size distribution shows no such separation; for the cubic distribution many spheres instead collect near $0.80\avg{\sigma}$, below the Z12 site size.
At $D=20\%$, the disordered states in Fig.~\ref{fig:sizes}(a) broaden to $D'=24\%$--$40\%$.

Sorting and crystallization proceed on similar time scales.
Tracing the spheres of the largest Laves grain at onset back in time, we find that with fixed or adaptive sizes they settle into their site-size ranges a median of $2\times10^3\,\tau$ before acquiring Laves environments (Sec.~S6.2).
This is close to our time resolution.
With adaptive sizes, sorting is local: spheres outside this grain match the site sizes only as often as expected by chance (Fig.~S5).
Local composition fluctuations have also been linked to crystal nucleation in size-disperse hard spheres~\cite{deJager2025}.

\textit{Beyond the global size ratio.}---Local size sorting can also yield a crystal when the effective size ratio of the overall distribution lies outside the binary window.
With the $1/3$ split, the inverse-cubic and uniform reference distributions reach the AlB$_2$ window only at $D\approx35\%$.
With fixed sizes, neither distribution forms AlB$_2$ up to $D=30\%$ within our simulation times.
Coslovich \textit{et al.}, however, observed partial crystallization into AlB$_2$ at $\phi=0.648$ and $D\approx23\%$~\cite{Coslovich2018}.
With adaptive sizes, the inverse-cubic distribution develops AlB$_2$ order at most state points with $0.62\le\phi\le0.64$ and $20\%\le D\le24\%$.
About a quarter of the $N=1000$ simulations in this region pass our tests for AlB$_2$ crystals (Sec.~S7.1); for the uniform distribution, only one simulation passes.
With $N=5000$, four of five inverse-cubic simulations at selected state points form AlB$_2$ domains of $1100$--$1600$ spheres that span the periodic box and coexist with fluid [Fig.~\ref{fig:snap}(d)].
Once formed, the AlB$_2$ order persists to the end of the simulations (Fig.~S6).

In contrast to Laves crystallization, AlB$_2$ formation is accompanied by a substantial increase in dispersity, to $D'\approx30\%$.
Yet the global size ratio, $\alpha=0.60$--$0.63$, still lies above the binary AlB$_2$ window ($0.46\le\alpha\le0.565$)~\cite{Bommineni2017,Bommineni2020}.
In the crystal, however, the site-size ratio is $0.524$--$0.583$ (mean $0.557$), in or close to the binary window.
Only $17\%$--$23\%$ of all spheres belong to the large-size population of the resulting bimodal distribution, fewer than the one third assumed in the split.
Such an excess of small spheres promotes AlB$_2$ crystallization in binary mixtures~\cite{LaCour2022}.
The crystal achieves the required size contrast and composition locally despite the global excess of small spheres.

The converse also occurs: the effective size ratio can lie within a binary window without the crystal forming.
None of the three distributions forms NaZn$_{13}$ in the explored range, although the $1/14$ split of the inverse-cubic reference distribution enters the binary NaZn$_{13}$ window at $D\approx25\%$--$30\%$.
For NaZn$_{13}$ configurations from additional capped log-normal simulations and our earlier Gaussian simulations~\cite{Bommineni2019}, the site-size ratio is $0.527$--$0.563$, in or close to the binary window (Fig.~S7 and Sec.~S7.2).

\textit{Discussion.}---A size-disperse system does not need a binary size distribution to form a binary crystal: the crystal takes the sizes it needs from the continuous distribution or develops them as it grows.
The binary windows are thus a better guide to the size contrast selected within a crystal than to the conditions under which it forms.
Here $\alpha$ changes little with distribution shape at fixed $D$, so it is difficult to distinguish the roles of the two parameters.
Distributions with equal $D$ but markedly different $\alpha$ would provide a more stringent test.
A single ratio captures neither the widths of the size populations nor the supply of spheres of suitable sizes.

Our state diagrams record spontaneous crystallization within finite simulation times, not equilibrium phase behavior.
The binary Laves crystallization window is close to the range $0.74\le\alpha\le0.84$ in which free-energy calculations find binary Laves phases stable~\cite{Hynninen2007}.
However, continuous size distributions introduce additional entropic contributions and allow further fractionation between crystal and fluid.
Whether the weak dependence on distribution shape extends to equilibrium remains open.

These findings suggest a design strategy: identify the size contrast and composition of a target binary crystal, then assess whether a continuous distribution can supply suitable particles.
For example, our three distributions give $\alpha=0.78$--$0.81$ at the dispersity $D=14\%$ of the silica colloids that form Laves crystals in experiments~\cite{Cabane2016,Bareigts2020}.
For particles with adaptive sizes, tuning their intrinsic size preferences can allow two size populations to emerge during self-assembly without synthesizing distinct species.

\medskip
\noindent\textit{Note added.}---During the final stages of preparing this manuscript, we became aware of a related study investigating the thermodynamic stability of complex crystals at freezing in hard-sphere systems with a Gaussian size distribution~\cite{Meilof2026}.

\begin{acknowledgments}
This work was supported by the Deutsche Forschungsgemeinschaft (DFG, German Research Foundation) through Project No. EN 905/2-2 (Project ID 338276051) and SFB 1411 (Project ID 416229255).
Computational resources were provided by the Erlangen Regional Computing Center (RRZE) and by the Department of Chemical Engineering, National Institute of Technology Warangal.
\end{acknowledgments}

\clearpage
\setcounter{figure}{0}
\setcounter{table}{0}
\setcounter{equation}{0}
\setcounter{section}{0}
\setcounter{secnumdepth}{2}
\renewcommand{\thefigure}{S\arabic{figure}}
\renewcommand{\thetable}{S\arabic{table}}
\renewcommand{\theequation}{S\arabic{equation}}
\renewcommand{\thesection}{S\arabic{section}}
\renewcommand{\thesubsection}{\thesection.\arabic{subsection}}
\makeatletter\renewcommand{\p@subsection}{}\makeatother
\begin{center}
\textbf{\large Supplemental Material}
\end{center}

\section{Model and methods}\label{sec:modelmethods}
\subsection{Model and size distributions}\label{sec:model}
We simulate $N$ hard spheres of equal mass $m$ in a cubic box of volume $V$ with periodic boundary conditions.
Lengths are measured in units of the mean diameter $\avg{\sigma}$ of the reference distribution and times in $\tau=\avg{\sigma}\sqrt{m/k_\mathrm{B}T}$.
The packing fraction is $\phi=(\pi/6V)\sum_i\sigma_i^3$.
We denote the dispersity of the reference distribution by $D$ and that of a configuration by $D'$, both calculated as $\sqrt{\avg{\sigma^2}-\avg{\sigma}^2}/\avg{\sigma}$ from the respective moments.
Diameters are drawn from one of three reference distributions $P(\sigma)$ with $\avg{\sigma}=1$ [Table~\ref{tab:parents}, Fig.~1(a) of the main text]: the inverse-cubic distribution, which is rich in small spheres, the uniform distribution, and the cubic distribution, which is rich in large spheres.
Each distribution is nonzero only between a smallest and a largest diameter, $\sigmin$ and $\sigmax$, which are fixed by the mean and $D$.
For $P(\sigma)\propto\sigma^p$ ($p=-3,0,3$), we define
\begin{equation*}
 I_k=\int_{\sigmin}^{\sigmax}\sigma^{p+k}\,d\sigma.
\end{equation*}
The normalization is $1/I_0$ and $\avg{\sigma^k}=I_k/I_0$, so the bounds follow from $I_1/I_0=1$ and $I_2/I_0=1+D^2$.
The cubic distribution exists only up to $D=1/\sqrt{24}\approx20.4\%$, where $\sigmin$ reaches zero.

\begin{table}[b]
\caption{\label{tab:parents}Reference size distributions, all with $\avg{\sigma}=1$.
Skewness and excess kurtosis for
$D=12\%$.}
\begin{ruledtabular}
\begin{tabular}{lll}
distribution & $P(\sigma)$ & skewness, kurtosis\\\hline
inverse-cubic & $\propto\sigma^{-3}$ on $[\sigmin,\sigmax]$ & $+0.44$, $-0.95$\\
uniform & const.\ on $[\sigmin,\sigmax]$ & $0$, $-1.20$\\
cubic & $\propto\sigma^{3}$ on $[\sigmin,\sigmax]$ & $-0.47$, $-0.87$\\
\end{tabular}
\end{ruledtabular}
\end{table}

\subsection{Effective size ratio}\label{sec:alphadef}
A crystal with two small spheres per large sphere, such as a Laves phase or AlB$_2$, requires both a size ratio and a composition.
We therefore split a distribution by number into its smallest two thirds and its largest third [Fig.~1(b) of the main text] and define the effective size ratio $\alpha=\avg{\sigma}_\mathrm{S}/\avg{\sigma}_\mathrm{L}$, the mean diameter of the small part divided by that of the large part.
For a crystal with $13$ small spheres per large sphere, such as NaZn$_{13}$, the split is $13/14$ to $1/14$ instead.
For a reference distribution, the diameter $\sigma_q$ that separates the two parts follows from
\begin{equation*}
 \int_{\sigmin}^{\sigma_q}P(\sigma)\,d\sigma=q,
\end{equation*}
where $q=2/3$ or $13/14$ is the number fraction of small spheres.
The two mean diameters are
\begin{align*}
 \avg{\sigma}_\mathrm{S}&=\frac{1}{q}\int_{\sigmin}^{\sigma_q}\sigma P(\sigma)\,d\sigma,\\
 \avg{\sigma}_\mathrm{L}&=\frac{1}{1-q}\int_{\sigma_q}^{\sigmax}\sigma P(\sigma)\,d\sigma.
\end{align*}
Of all partitions at the same composition, this one gives the largest mean diameter of the large spheres and, since $\avg{\sigma}=q\avg{\sigma}_\mathrm{S}+(1-q)\avg{\sigma}_\mathrm{L}$ is fixed, the smallest mean diameter of the small spheres.
It thus minimizes $\alpha$ over partitions of the entire distribution.
A crystal that takes only a subset of the spheres need not obey this bound.

For the $1/3$ split, the ratio decreases with $D$ in nearly the same way for all three shapes [Fig.~1(c) of the main text].
At $D=12\%$ the inverse-cubic distribution gives $\alpha=0.810$, close to the ideal Laves ratio $\sqrt{2/3}=0.816$.
Thermodynamic descriptions of hard-sphere mixtures use the moments of the size distribution~\cite{Boublik1970,Mansoori1971}, and mappings based on moments~\cite{Vaibhav2026} give lower ratios at high dispersity.
For a simulated configuration, we compute $\alpha$ from its sorted diameters.
For the distributions studied here, $\alpha$ and $D$ change together, so $\alpha$ serves to compare with binary mixtures rather than as a second, independent variable.

\subsection{Simulation method: fixed and adaptive sizes}\label{sec:move}
We perform event-driven molecular dynamics simulations~\cite{AlderWainwright1960,Bannerman2014} at fixed particle number and box volume.
For fixed sizes (static dispersity) we use particle swap moves~\cite{GrigeraParisi2001,Berthier2016,Ninarello2017}.
After every collision, the two colliding spheres attempt to exchange their diameters, $\sigma_i'=\sigma_j$ and $\sigma_j'=\sigma_i$.
Both spheres are displaced by $\Delta\mathbf{r}=\mathbf{r}_{ij}(\sigma_j-\sigma_i)/(\sigma_i+\sigma_j)$, where $\mathbf{r}_{ij}=\mathbf{r}_j-\mathbf{r}_i$ is the contact vector.
The pair stays in contact, and the shrinking sphere lies inside the volume it occupied before the move, so only the growing sphere can create an overlap.
The exchange is accepted if it overlaps no other sphere, and each sphere keeps its post-collision velocity.
For adaptive sizes (dynamic dispersity) we use resize moves at fixed total particle volume $V_\mathrm{p}=\sum_i v_i$, where $v_i=\pi\sigma_i^3/6$~\cite{Zhang1999,BommineniEngelJCP}.
Every $0.05\,\tau$ the dynamics is paused and $N$ resize attempts are made.
Unlike the earlier move~\cite{Bommineni2019}, which changed the sizes of colliding pairs, this move selects pairs at fixed time intervals independently of collisions.
Each attempt picks a sphere $i$ at random and a sphere $j$ at random among the spheres within a fixed center-to-center distance of $i$, chosen large enough to include every sphere that can touch $i$.
Because the positions do not change during the attempts, the pair is chosen with the same probability in the forward and the reverse move.
We propose to change the volume $v_i$ of sphere $i$ by an amount drawn uniformly from $[-\Delta v/2,\Delta v/2]$, and $v_j$ by the opposite amount.
The reference distribution contributes an intrinsic free energy $-k_\mathrm{B}T\ln P(\sigma_i)$ per sphere, as in a semigrand ensemble~\cite{KofkeGlandt1988,BolhuisKofke1996,WildingSollich2010}.
At fixed positions, the joint size distribution in diameter coordinates is proportional to $\delta(\sum_i v_i-V_\mathrm{p})\prod_i P(\sigma_i)$ for nonoverlapping configurations and zero otherwise.
Because the proposal is symmetric in volumes, we transform this weight to volume coordinates using $d\sigma_i/dv_i=2/(\pi\sigma_i^2)$.
An attempt is accepted with probability
\begin{equation}\label{eq:resize}
\min\Big\{1,\;\frac{P(\sigma_i')P(\sigma_j')}{P(\sigma_i)P(\sigma_j)}\Big(\frac{\sigma_i\sigma_j}{\sigma_i'\sigma_j'}\Big)^{2}\Big\},
\end{equation}
where the second factor comes from the Jacobian of the transformation.
Attempts that create an overlap or a diameter outside $[\sigmin,\sigmax]$ are rejected.
In an ideal gas, the joint distribution of diameters is therefore that of draws from $P(\sigma)$ conditioned on the total particle volume.
The single-particle distribution need not be exactly $P(\sigma)$ in a finite system.
At higher density, the nonoverlap condition further biases the sizes.
In dilute tests we recover $P(\sigma)$ within statistical error for all three shapes (Sec.~\ref{sec:dilute}).
The step $\Delta v$ is adjusted during the first $2\times10^4\,\tau$ to an acceptance of about $0.4$ and then kept fixed.
It affects the rate of size sampling but not the target distribution.
Crystallization times refer to the simulation protocol, not to the physical dynamics of colloids.

\subsection{Simulation runs}\label{sec:runs}
Each simulation starts from a random fluid configuration generated at the given $\phi$ and $D$.
For the state diagrams we use $N=1000$ spheres on a grid $0.53\le\phi\le0.63$, $1\%\le D\le20\%$, with steps of $0.01$ in $\phi$ and one percentage point in $D$, and analyze the configuration at $t=4\times10^5\,\tau$, as in Ref.~\cite{Bommineni2019}.
For fixed and adaptive sizes separately, each state point is simulated with two independent seeds, and with four seeds near the boundaries between regions.
Selected simulations are continued to $10^6\,\tau$, and representative crystals are grown with $N=5000$ up to $10^6\,\tau$.
At high dispersity, $0.62\le\phi\le0.65$ and $20\%\le D\le30\%$ (within the allowed range of each distribution), we simulate both fixed and adaptive sizes and test selected AlB$_2$ state points with $N=5000$.

\subsection{Structure analysis}\label{sec:analysis}
We classify each sphere by comparing its Voronoi index with a library of reference crystals and fluids~\cite{Bommineni2019,Engel2021injavis}.
We distinguish face-centered cubic (fcc) and hexagonal close-packed (hcp) environments but group them as close-packed in the state diagrams.
We group the hexagonal C14 (MgZn$_2$) and cubic C15 (MgCu$_2$) structures as Laves.
Laves crystals have small-sphere sites with $12$ neighbors (Z12) and large-sphere sites with $16$ neighbors (Z16).
The Laves fraction $f_\mathrm{L}$ is the fraction of spheres whose environment, averaged over their Voronoi neighbors, matches a Laves (C14 or C15) reference.
A simulation counts as Laves only if Z16 sites make up at least $3\%$ of the system, about a tenth of their fraction in a perfect Laves crystal; otherwise we set $f_\mathrm{L}$ to zero.
Each state point is labeled by the crystal that forms in at least half of its simulations.
Simulations labeled close-packed are checked with two further measures of crystallinity (Sec.~\ref{sec:structure}).
The time to first Laves, $t_\mathrm{L}$, is the time of the first saved configuration (every $10^3\,\tau$) with $f_\mathrm{L}\ge0.05$.
Medians of $t_\mathrm{L}$ include only simulations that form Laves by $4\times10^5\,\tau$; medians over all simulations, which count those without Laves as $t_\mathrm{L}>4\times10^5\,\tau$, are discussed in Sec.~\ref{sec:lavestimes}.

\section{Checks of the methods}\label{sec:methods}
\subsection{Resize move in a dilute system}\label{sec:dilute}
In a dilute system the spheres hardly interact, so we expect the size distribution to be close to the reference $P(\sigma)$.
We ran $200$ independent replicas per distribution ($N=1000$, $\phi=0.01$, $D=12\%$) and compared their final diameters with diameters drawn directly from $P(\sigma)$.
The histograms, means, and dispersities agree within statistical error.
Without the Jacobian $(\sigma_i\sigma_j/\sigma_i'\sigma_j')^2$, the move narrows the distribution to $D'=11.5\%$--$11.8\%$, far outside the statistical error.

\subsection{Reproducibility and system size}\label{sec:repro}
Two independent runs give the same structure at $94\%$ of the state points with fixed sizes and $95\%$ with adaptive sizes; they differ only on the boundaries between regions, where we ran two more seeds.
The state diagrams with $N=5000$ (inverse-cubic and uniform distributions, fixed sizes) agree with those for $N=1000$ at $95\%$ and $94\%$ of the state points, respectively, as often as two independent runs at the same system size agree.
The Laves region begins at the same packing fraction and covers the same dispersities, within one grid step.

\subsection{Structure identification}\label{sec:structure}
To check the close-packed label, we calculate a bond-order solid fraction~\cite{tenWolde1996} and examine the Bragg intensity; a simulation labeled close-packed counts as amorphous if neither indicates crystallinity.
This check moved $5\%$--$7\%$ of the state points from close-packed to amorphous and did not change the Laves regions.
Conversely, all configurations with a Laves fraction $f_\mathrm{L}\ge0.05$ except one show Bragg peaks.
For the cubic distribution with fixed sizes just above the upper size-ratio boundary of the Laves window [Fig.~2(c) of the main text], the simulations on which the two measures disagree contain Laves fractions of $0.15$--$0.26$, and we label them Laves rather than close-packed.

\section{Close-packed crystals at low dispersity}\label{sec:poly}
Theory predicts that, above the terminal dispersity, the fluid fractionates into several fcc crystals with different mean sizes~\cite{Bartlett1998,FasoloSollich2003,SollichWilding2010}.
In our simulations, close-packed crystallization ends near the terminal dispersity (Sec.~\ref{sec:regions}), and at lower dispersity we often find polycrystals.
We identified fcc and hcp grains of at least $100$ spheres in the $N=5000$ state diagrams by polyhedral template matching~\cite{Larsen2016}.
Half to two thirds of the close-packed simulations contain more than one grain.
To test whether the grains differ in size, we compared their mean diameters with those obtained after reshuffling the diameters in spatial blocks, which keeps local size correlations.
The grains differ significantly in only a quarter (inverse-cubic) and a tenth (uniform) of the polycrystals, and even there by only a few percent.
In the polycrystal of Fig.~3(a) of the main text, the ten grain means lie within $2.3\%$ of the box mean, and the spread of diameters within one grain ($3\%$--$4\%$) is as large as the differences between grains.
These polycrystals thus show little size fractionation between grains, in contrast with Laves and AlB$_2$ crystals, which sort the spheres onto two types of site.
This does not directly test the equilibrium prediction: our polycrystals lie below or near the terminal dispersity, and swap moves exchange sizes only between colliding spheres, so sizes move between grains only slowly.

\section{State diagrams and the effective size ratio}\label{sec:sizeratio}
\subsection{Regions of the state diagrams}\label{sec:regions}
In the state diagrams of Fig.~2 of the main text, with fixed sizes, the Laves region begins at $\phi=0.58$--$0.60$ and extends over $D=8\%$--$18\%$, and close-packed crystallization ends at $D=7\%$--$9\%$.
With adaptive sizes, the Laves region begins at $\phi=0.58$--$0.59$ and extends over $D=7\%$--$16\%$, and close-packed crystallization ends at $D=7\%$--$8\%$.
Across the three distributions, the edges of the Laves region in $D$ agree within two percentage points at most packing fractions; the cubic region is narrower near its onset.
Laves crystals in a similar range of dispersity were also found for a Gaussian distribution~\cite{Bommineni2019} and for four distribution shapes at a single dispersity~\cite{Lindquist2018}.
The bcc region at $\phi=0.58$--$0.60$ and $D=7\%$--$9\%$ is narrow: one to four state points per distribution with fixed sizes and a single state point of the uniform distribution with adaptive sizes.
At $N=5000$, however, bcc grows into a grain that contains about $60\%$ of the spheres [Fig.~3(b) of the main text].

\subsection{State diagrams against the effective size ratio}\label{sec:collapse}
\begin{figure*}[t]
\includegraphics[width=\textwidth]{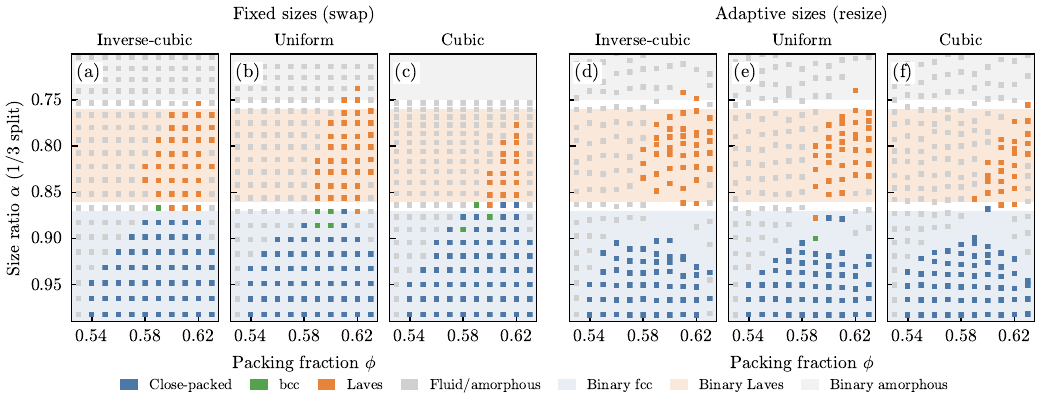}
\caption{\label{fig:alpha}The state diagrams of Fig.~2 of the main text with the dispersity replaced by the effective size ratio $\alpha$ (1/3 split, from the final diameters of each simulation, mean over simulations).
(a)--(c) Fixed sizes, (d)--(f) adaptive sizes.
The $\alpha$ axis is reversed so that it runs like $D$ in Fig.~2.
Horizontal bands: binary spontaneous crystallization windows~\cite{Bommineni2020} for fcc ($\alpha\ge0.87$) and Laves ($0.76$--$0.86$), and amorphous states ($0.57$--$0.75$).}
\end{figure*}

Figure~\ref{fig:alpha} shows the same state diagrams against the effective size ratio $\alpha$ instead of the dispersity.
The Laves regions of all three distributions lie mostly within the binary crystallization window, close to the range $0.74$--$0.84$ in which free-energy calculations find binary Laves phases stable~\cite{Hynninen2007}.
For adaptive sizes, this comparison uses the final rather than the reference size distribution.
To compare variables, we measured the spread of each edge of the Laves region across the three distributions, divided by the width of the region.
Within the resolution of one percentage point in $D$, $\alpha$ does not align the edges better than $D$ does, and neither do other size ratios such as one based on moments~\cite{Vaibhav2026}.

\subsection{Onset of the Laves region}\label{sec:onset}
\begin{figure}[t]
\includegraphics[width=\columnwidth]{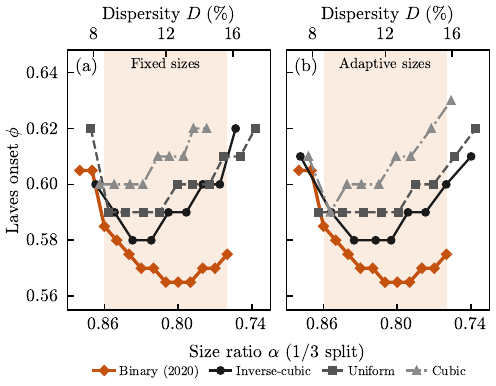}
\caption{\label{fig:onset}Onset of the Laves region: lowest packing fraction at which Laves forms against the size ratio $\alpha$, for binary hard spheres with two small spheres per large sphere~\cite{Bommineni2020} and for the three distributions (Fig.~2 of the main text; each $D$ placed at the mean $\alpha$ of its simulations).
Shaded: binary Laves window.
Top axis: dispersity of the inverse-cubic distribution with that $\alpha$; the uniform distribution lies within $0.8$ percentage points of it and the cubic distribution up to $4$ percentage points higher.}
\end{figure}

At equal $\alpha$, the Laves region of the size-disperse spheres begins at a higher packing fraction than that of binary hard spheres, by about $0.02$ for the inverse-cubic and uniform distributions and $0.03$ for the cubic distribution, for both fixed and adaptive sizes (Fig.~\ref{fig:onset}).
The size-disperse onsets approximately follow the binary onset.
The shift is resolved only to the grid step of $0.01$ in $\phi$, and the binary onsets come from simulations without swap moves and with a different system size.

We compare crystallization within finite simulation times, not equilibrium coexistence boundaries.

\section{Time to first Laves and Laves fraction}\label{sec:laves}
\subsection{Time to first Laves}\label{sec:lavestimes}
The time to first Laves in Fig.~4(a,b) of the main text is the median over the simulations that form Laves.
For the inverse-cubic and uniform distributions, with fixed or adaptive sizes, $t_\mathrm{L}$ is shortest, about $10^4\,\tau$, at $\alpha=0.80$--$0.85$.
Toward both edges of the window, $t_\mathrm{L}$ rises to $2\times10^4$--$2\times10^5\,\tau$; near the lower edge, only $33\%$--$60\%$ of the simulations form Laves at all.
The cubic distribution forms Laves more slowly at every $\alpha$ ($t_\mathrm{L}\ge2.8\times10^4\,\tau$); with fixed sizes, its $t_\mathrm{L}$ is shortest at the upper edge of the window.

We test the robustness of this minimum in three ways.
First, when the simulations without Laves by $4\times10^5\,\tau$ are counted as $t_\mathrm{L}>4\times10^5\,\tau$, the median is still shortest at $0.800\le\alpha<0.850$, except for the cubic distribution with fixed sizes, where it is shortest at $0.850\le\alpha<0.875$.
Second, when times are compared at equal distance above the onset of the Laves region instead of at fixed $\phi$, the inverse-cubic and uniform distributions still form Laves within about $10^4\,\tau$, and the cubic distribution with fixed sizes several times later.
Third, swap moves are accepted less often at high dispersity, $0.18$ of the attempts at $D=6\%$ against $0.06$--$0.08$ at $D=20\%$, so how fast the sizes mix depends on $D$.
Resize moves, in contrast, are accepted at about $0.4$ at every dispersity and give the minimum at the same $\alpha$.
The lower swap acceptance at high dispersity is therefore not sufficient to explain the minimum.

\subsection{Laves fraction and supply of site sizes}\label{sec:lavessupply}
\begin{figure}[t]
\includegraphics[width=\columnwidth]{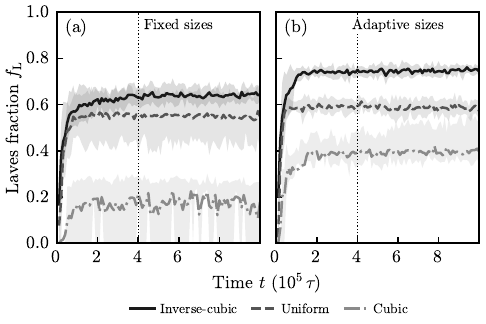}
\caption{\label{fig:long}Laves fraction against time for simulations continued to $10^6\,\tau$ at Laves state points ($N=1000$, $\phi=0.59$--$0.62$, $D=10\%$--$16\%$).
Lines: mean; bands: interquartile range; dotted line: $4\times10^5\,\tau$, the time of Figs.~2 and 4 of the main text.
Because these simulations were selected at Laves state points, their Laves fractions are higher than the averages in Fig.~4 of the main text.}
\end{figure}

The Laves fraction in Fig.~4(c,d) of the main text is computed at $4\times10^5\,\tau$.
Simulations at selected Laves state points continued to $10^6\,\tau$ show that the fraction has nearly reached a plateau by $4\times10^5\,\tau$: the ranking of the three distributions does not change, and no Laves crystal appears for the first time after $4\times10^5\,\tau$ in these runs (Fig.~\ref{fig:long}).

\begin{figure}[t]
\includegraphics[width=\columnwidth]{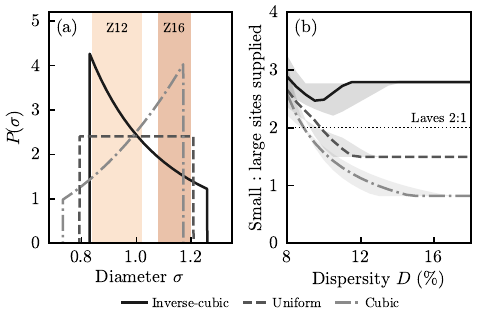}
\caption{\label{fig:supply}Supply of the Laves site sizes.
(a) Reference distributions at $D=12\%$ with the Z12 and Z16 site sizes for $\alpha=\sqrt{2/3}$; shaded: $\pm1.5$ standard deviations of the site diameters.
(b) Number of spheres near the small site size per sphere near the large site size; line: $\pm1.5$ standard deviations; band: $\pm1$ to $\pm2$ standard deviations; dotted line: $2$, the Laves composition.}
\end{figure}

The cubic distribution forms the least Laves crystal, and it also contains the fewest spheres near the small site size of a Laves crystal (Fig.~\ref{fig:supply}).
For the ideal size ratio $\alpha_0=\sqrt{2/3}$ and mean diameter one, the two site sizes are $3\alpha_0/(2\alpha_0+1)=0.930$ and $3/(2\alpha_0+1)=1.139$.
We count the spheres within the spread of diameters measured on each site type, with relative standard deviations of $6.6\%$ on Z12 and $3.6\%$ on Z16 sites.
If $p_\mathrm{S}$ and $p_\mathrm{L}$ are the fractions of spheres in the two nonoverlapping size intervals, the stoichiometry requires $f_\mathrm{L}\le\min(3p_\mathrm{S}/2,3p_\mathrm{L})$ if only these spheres can join the crystal.
This supply is not a hard limit: under this restriction, the Laves fraction at $D=12\%$ could not exceed $0.56$--$0.67$, yet the best simulations of the inverse-cubic and uniform distributions reach $0.75$--$0.78$.
Only the cubic distribution with fixed sizes stays below the bound.
Near the onset of its Laves region, the cubic distribution reaches $f_\mathrm{L}=0.84$ with adaptive sizes but only $0.42$ with fixed sizes.

\section{Size sorting and size adaptation}\label{sec:adaptive}
\subsection{Site occupation and dispersity}\label{sec:siteoccupation}
In the Laves crystals with $N=1000$, $95\%$--$96\%$ of the spheres on Z16 sites belong to the largest third of all spheres and $99\%$ of those on Z12 sites to the smallest two thirds, for both fixed and adaptive sizes.
The median absolute difference between the site-size ratio (the mean Z12 diameter divided by the mean Z16 diameter) and $\alpha$ of the same configuration is less than $0.01$.
The difference is at most $0.02$ at any dispersity.

For crystalline states in Fig.~5(a) of the main text, the measured dispersity $D'$ stays within $1.5$ percentage points of $D$, and at $D=12\%$ the fluid also stays close to $D$.
At $D=20\%$, the disordered states in the same figure broaden: $D'$ reaches $24\%$--$28\%$ for the inverse-cubic and uniform distributions and $30\%$--$40\%$ for the cubic distribution, more at higher $\phi$.

In fluid simulations of the cubic distribution at $D=12\%$ and $\phi=0.57$, many spheres collect near $0.80\avg{\sigma}$, below the Z12 site size, so that the fluid size distribution has a peak there [Fig.~5(d) of the main text].
For the inverse-cubic and uniform distributions, the fluid size distribution shows no dip and only a shallow one, respectively, between the two site sizes [Fig.~5(b,c) of the main text].
The two Laves site-size populations thus emerge where the crystal grows.
Size fractionation also occurs in silica colloids with $14\%$ dispersity that segregate into coexisting bcc and Laves crystals~\cite{Cabane2016}.

\subsection{Sorting before and during crystallization}\label{sec:sorttime}
\begin{figure}[t]
\includegraphics[width=\columnwidth]{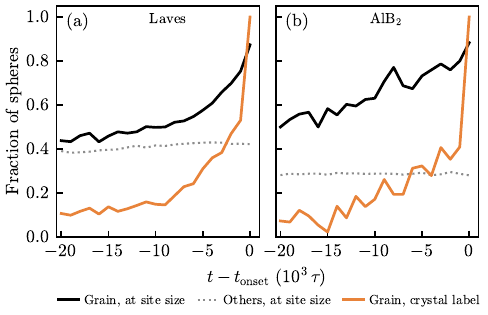}
\caption{\label{fig:sorting}Size sorting around the onset of crystallization ($N=1000$, adaptive sizes).
The spheres of the largest crystal grain at onset (``grain'') are followed back in time: fraction at their site size, the same fraction for all other spheres (``others''), and fraction already carrying the crystal label.
Median over the simulations that form (a) Laves and (b) AlB$_2$.
Others: all spheres outside the grain; their fraction (about $0.4$ for Laves, $0.3$ for AlB$_2$) is the level expected by chance for the width of the size windows.
The grain is defined at onset, so its crystal-label fraction is $1$ there by construction.
The curves count spheres at their site size in each configuration; the lead quoted in the text is the median time, per sphere, between entering and thereafter remaining in the site-size range and receiving the crystal label.}
\end{figure}

To test whether the sizes sort before the crystal forms or together with it, we followed the spheres of the largest crystal grain at the onset of order back in time (Fig.~\ref{fig:sorting}).
We counted how many of them already have the diameter of their site, that is, a diameter within $\pm1.5$ standard deviations of the mean diameter of that site type in the final crystal.
For Laves with adaptive sizes, this fraction rises from $0.44$ at $2\times10^4\,\tau$ before onset to $0.87$ at onset, against about $0.4$ for the other spheres.
The diameter of a sphere reaches its site size a median of $2\times10^3\,\tau$ before the sphere is labeled Laves.
The same holds with fixed sizes.
This lead equals two saved configurations, close to the time resolution, so sizes and structure develop on similar time scales.
We cannot resolve which process initiates the other.
For AlB$_2$, the lead is about $10^4\,\tau$, but this value is less certain: the first grains are small, and for the large sites, reaching the site size mostly means being among the largest spheres.
Sorting is thus local; the other spheres match the site sizes only as often as expected by chance.
Crystal nucleation in size-disperse hard spheres also starts locally, in regions rich in larger particles~\cite{deJager2025}.
With fixed or adaptive sizes, no sphere of the Laves grain is bcc before onset, and the close-packed fraction of these spheres stays below that of the other spheres.
The grain forms from the fluid and from Frank--Kasper-type environments that match no reference crystal.

\section{High dispersity}\label{sec:highD}
\subsection{\texorpdfstring{AlB$_2$}{AlB2}}\label{sec:alb2}
We identify an AlB$_2$ crystal if a grain of at least $50$ spheres matches an ideal AlB$_2$ crystal, or if the diffraction peaks of the largest third of the spheres index to a hexagonal lattice with $c/a\approx1$.
If neither holds but the large spheres form simple-hexagonal environments and the small spheres sit in their trigonal prisms, we say the simulation shows AlB$_2$ environments.
Ideal AlB$_2$ crystals pass the test, and fcc crystals and dense fluids fail it.
We use this test for the AlB$_2$ crystals of Fig.~3(d) of the main text.

\begin{figure}[t]
\includegraphics[width=\columnwidth]{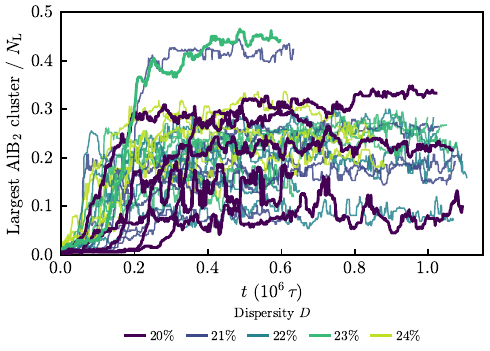}
\caption{\label{fig:alb2}Size of the largest simple-hexagonal (AlB$_2$) cluster, normalized by the stoichiometric number of large spheres $N_\mathrm{L}=333$, against time in the inverse-cubic simulations with adaptive sizes that show AlB$_2$ order ($N=1000$, $0.62\le\phi\le0.64$).
Thick lines: AlB$_2$ confirmed; thin lines: AlB$_2$ environments only (one connected region that fails both tests); colors: dispersity $D$.
Running median over $2\times10^4\,\tau$, which removes isolated configurations misclassified by the neighbor cutoff.}
\end{figure}

With adaptive sizes, the inverse-cubic distribution shows AlB$_2$ order at most state points with $0.62\le\phi\le0.64$ and $20\%\le D\le24\%$.
About a quarter of the $N=1000$ simulations in this region pass the test.
In the remaining simulations that show AlB$_2$ order, the spheres with AlB$_2$ environments form one connected region, but this region is too defective to pass either test.
The order appears within $3\times10^5\,\tau$, grows, and then stays until the end of each simulation (Fig.~\ref{fig:alb2}).
The site-size ratio is $0.524$--$0.583$ (mean $0.557$).
The final diameters of these simulations form two peaks.
When the diameters are split at the minimum between the peaks, $17\%$--$23\%$ of the spheres belong to the large-size population.
This gives three to five small spheres per large sphere, more than the two of the AlB$_2$ composition.
The $1/3$ split of all spheres gives $\alpha=0.60$--$0.63$, above the binary AlB$_2$ window ($0.46\le\alpha\le0.565$)~\cite{Bommineni2020}, although the site-size ratios lie in or near the window.
Because the sizes adapt, the measured dispersity of these simulations exceeds $D$: $D'=27\%$--$33\%$ with $N=1000$ and $26\%$--$32\%$ with $N=5000$.
With $N=5000$, four of five simulations form AlB$_2$ domains of $1100$--$1600$ spheres that span the periodic box.
With adaptive sizes, only one simulation of the uniform distribution passes the test.
With fixed sizes, no simulation of the inverse-cubic or uniform distribution at $20\%\le D\le30\%$ shows AlB$_2$ order within the simulation time.
These include inverse-cubic simulations at $27\%\le D\le30\%$, continued to $(0.5$--$1.0)\times10^6\,\tau$; this range covers most of the measured dispersity $D'=27\%$--$33\%$ of the AlB$_2$ simulations with adaptive sizes.
Simulations at $20\%\le D\le23\%$ were continued up to $1.6\times10^6\,\tau$.
This does not rule out AlB$_2$ with fixed sizes at higher packing fraction or after longer times.
Coslovich \textit{et al.} observed partial crystallization into AlB$_2$ for the inverse-cubic distribution with $D\approx23\%$ and swap moves at $\phi=0.648$, with a site-size ratio of about $0.5$, inside the binary AlB$_2$ window~\cite{Coslovich2018}.

\begin{figure*}[t]
\includegraphics[width=0.85\textwidth]{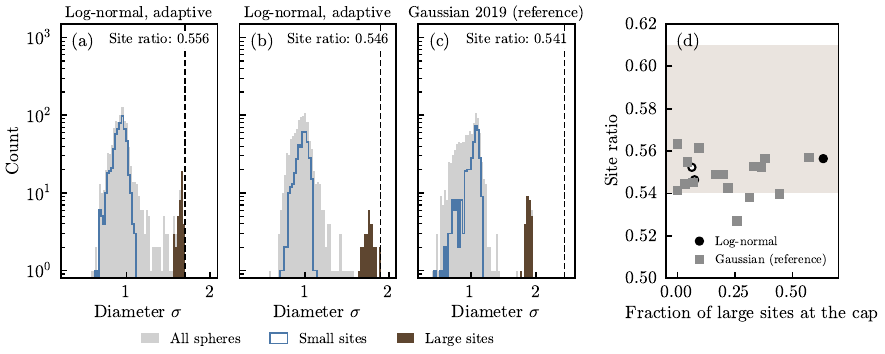}
\caption{\label{fig:ab13}NaZn$_{13}$ site sizes.
(a)--(c) Diameter distributions in NaZn$_{13}$ configurations, with the cap on the diameter (dashed) and the site-size ratio (mean small-site over mean large-site diameter).
(a) Log-normal distribution with adaptive sizes, $\phi=0.63$, $D=14\%$, cap $1.70\avg{\sigma}$; (b) the same at $\phi=0.61$, $D=12\%$, cap $1.90\avg{\sigma}$, a candidate without Bragg peaks; (c) Gaussian simulation of Ref.~\cite{Bommineni2019}, $\phi=0.63$, $D=18\%$, cap $2.43\avg{\sigma}$.
(d) Site-size ratio against the fraction of large sites at the cap for all configurations (open symbol: the candidate of panel b); band: binary NaZn$_{13}$ window.}
\end{figure*}

\subsection{\texorpdfstring{NaZn$_{13}$}{NaZn13}}\label{sec:ab13}
None of the three distributions of the main text forms NaZn$_{13}$ (AB$_{13}$) in the runs at $20\%\le D\le30\%$ (within the allowed range of each distribution).
The inverse-cubic distribution with adaptive sizes contains about twice as many spheres with $\sigma\ge1.6\avg{\sigma}$ as NaZn$_{13}$ needs, and the $1/14$ split of its reference distribution enters the NaZn$_{13}$ window at $D\approx25\%$--$30\%$ [Fig.~1(c) of the main text].
For NaZn$_{13}$, neither the size ratio of the overall distribution nor the supply of large spheres is sufficient to predict crystallization.
In NaZn$_{13}$ configurations from additional log-normal simulations and from the Gaussian simulations of Ref.~\cite{Bommineni2019}, the large sites hold a separate population of the largest spheres (Fig.~\ref{fig:ab13}).
Unlike the three distributions of the main text, the log-normal and Gaussian distributions have unbounded upper tails, so we impose a maximum diameter.
The site-size ratio is $0.527$--$0.563$, inside or just below the binary NaZn$_{13}$ window.
Within the configurations analyzed, we see no systematic dependence of the site-size ratio on how many large-site spheres sit at the cap.
This does not rule out an effect of the cap on crystallization itself.

\end{document}